\documentclass[aps,preprint,groupedaddress,nofootinbib,longbibliography]{revtex4-2}
\usepackage{amssymb}
\usepackage{amsmath}
\usepackage{txfonts}
\usepackage{epsfig}
\usepackage{caption}
\usepackage{float}
\usepackage{indentfirst}
\usepackage[breaklinks,colorlinks,citecolor=green,urlcolor=magenta,linkcolor=red]{hyperref}
\usepackage{graphicx,subfig}
\usepackage{epstopdf}
\usepackage{diagbox}
\usepackage{threeparttable}
\usepackage{array}
\usepackage{multirow}
\usepackage{tikz}
\usetikzlibrary{arrows.meta}
\usepackage{xcolor}
\usepackage{booktabs}

\begin{document}
	
	\title{$C\!P$ asymmetries for ${D}^{+}\rightarrow K^{+}K^{-}\pi^{+}$ in phase space \\around the resonances ${\overline{K}}^{*}_{0}(700)$ and ${\overline{K}}^{*}(892)^{0}$}
	\author{Jian-Yu Yang}
	\email{yangjy@stu.usc.edu.cn}
	\affiliation{School of Nuclear Science and Technology, University of South China, Hengyang, Hunan 421001, China}
	\author{Zhen-Hua Zhang}
	\email[corresponding author, ]{zhangzh@usc.edu.cn}
	\affiliation{School of Nuclear Science and Technology, University of South China, Hengyang, Hunan 421001, China}
	\date{\today}
	
	\begin{abstract}
		In multi-body decays of charmed mesons, the interference among intermediate resonances can influence CP asymmetries and provide a way to study CP violation. In this paper, we study CP violation in the decay channel $D^+\to K^+K^-\pi^+$. The analysis focuses on how the interference between ${\overline{K}}^{*}_{0}(700)$ and ${\overline{K}}^{*}(892)^{0}$ affects the forward-backward asymmetry (FBA) and the FBA induced CP asymmetry (FB-CPA). We study how the FBA and FB-CPA depend on the relative strong phase. We extend the discussion to the corresponding observables defined with the sign factor $\mathrm{sgn}(s-m_P^2)$. The FB-CPA with the sign factor can remain non-zero when the contributions from $s<m_P^2$ and $s>m_P^2$ cancel in the FB-CPA. The analysis indicates that the FB-CPAs around the ${\overline{K}}^{*}(892)^{0}$ resonance region can reach $\mathcal{O}(10^{-4})$. We suggest that these observables may be useful for future studies of resonance interference and local CP violation in multi-body decays of charmed mesons.
	\end{abstract}
	\maketitle

	\section{\label{sc:introduction} Introduction}
	CP violation (CPV) is central to particle physics. It was first observed in the neutral kaon system in 1964, motivating extensive studies of CP violation in heavy flavor physics \cite{Christenson:1964fg}. In the Standard Model, CP violation arises from an irreducible complex phase in the Cabibbo-Kobayashi-Maskawa (CKM) matrix \cite{Cabibbo:1963yz,Kobayashi:1973fv}. Over the past few decades, CP violation has been observed in the $B$ meson, $B_s$ meson, and $D$ meson systems, with all measurements to date in agreement with the Standard Model \cite{BaBar:2001pki,Belle:2001zzw,LHCb:2013syl,LHCb:2019hro}. CP violation has recently been observed in the $\Lambda_b^0$ decay process $\Lambda_b^0\to p K^- \pi^+\pi^-$ \cite{LHCb:2025ray}. More broadly, it constitutes one of the three Sakharov conditions required to explain the baryon asymmetry of the Universe \cite{Sakharov:1967dj}. However, the amount of CP violation accommodated within the Standard Model is insufficient to explain the observed baryon asymmetry \cite{Huet:1994jb}. This sustained experimental progress calls for corresponding advances in the theoretical description of CP-violating observables, particularly in decays with complex resonance structure.

	Direct CP violation requires at least two interfering amplitudes with a nonvanishing difference in both their weak and strong phases. The weak phase originates from the complex phase of the CKM matrix, while the strong phase is generated by long-range hadronic dynamics \cite{ParticleDataGroup:2026mpi}. Due to its richer phase space structure, a three-body decay may offer substantially greater sensitivity than a two-body decay to the relative phases of the contributing amplitudes \cite{Bediaga:2009tr}. Since the strong phase variation can partially cancel out the global CP asymmetry, local measurements are essential for extracting CP violation. The LHCb collaboration has observed large local CP asymmetries in several charmless three-body $B$ meson decays, concentrated in regions of resonance interference and exceeding the results integrated over phase space \cite{LHCb:2014mir}; more recently, it measured CP asymmetries in charmless three-body ${B}^{\pm}$ decays and studied how they are distributed across the three-body phase space \cite{LHCb:2022fpg}. In particular, an amplitude analysis of $B^{+}\rightarrow {\pi }^{+}{\pi }^{+}{\pi }^{-}$ revealed CP violation arising from the interference between the S-wave ${\pi }^{+}{\pi }^{-}$ and the P-wave $\rho {\left(770\right)}^{0}$ amplitudes \cite{LHCb:2019jta}.
	
	These observations suggest that resonance interference is a useful way of understanding CP violation in multi-body meson decays \cite{Zhang:2013oqa}. The same mechanism can also be tested in charm meson decays, where CP asymmetries are expected to be small in the Standard Model (SM) \cite{LHCb:2011nqf}, making observables directly related to interference effects of particular interest. Theoretical studies have examined three-body $D$ meson decays involving scalar resonances and CP violation in those involving vector resonances \cite{Cheng:2022vbw,Cheng:2021yrn}. For $D^{+} \to K^{+} K^{-} \pi^{+}$, CP violation has been searched for by the BaBar, CLEO, and LHCb collaborations \cite{BaBar:2005enq,CLEO:2008msk,LHCb:2011nqf}. More recently, LHCb compared the phase space distributions of $D^{+} \to K^{+} K^{-} \pi^{+}$ and $D^{-} \to K^{-} K^{+} \pi^{-}$ decays and measured CP asymmetry observables in the $\phi\pi^+$ and $\bar{K}^{*0}K^+$ regions \cite{LHCb:2024rkp}. No evidence for CP violation was found.
	
	In this paper, we study the decay channel $D^{+} \to K^{+} K^{-} \pi^{+}$ and concentrate on the phase space region where the scalar resonance ${\overline{K}}^{*}_{0}(700)$ and the vector resonance ${\overline{K}}^{*}(892)^{0}$ overlap. Interference between S-wave and P-wave amplitudes can generate a forward-backward asymmetry (FBA) in the helicity angle distribution. By comparing this asymmetry with that in the CP-conjugate decay, we can determine the forward-backward asymmetry induced CP asymmetry (FB-CPA). FB-CPA has been proposed as an additional observable for studying CP violation associated with resonance interference in multibody decays \cite{Zhang:2021zhr}. Its application within the interference region of the decay ${B}^{\pm}\rightarrow \pi^{\pm}\pi^{+}\pi^{-}$ has also been studied using LHCb data \cite{Wei:2022zuf}. We also weight the corresponding observables by the sign factor $\mathrm{sgn}(s-m_P^2)$ to examine cancellations between contributions from $s<m_P^2$ and $s>m_P^2$.
	
	This paper proceeds as follows. In Sec. \ref{sec:FBA}, we present definitions of FBA and FB-CPA. In Sec. \ref{sec:DecayAmp}, we present the decay amplitudes of the decay channel ${D}^{+}\rightarrow K^{+}K^{-}\pi^{+}$, where we focus mainly on the phase space region where both the intermediate resonances $\overline{K}^{*}(892)^{0}$ and $\overline{K}^{*}_{0}(700)$ dominate. In Sec. \ref{sec:ResDis}, we analyze the results and discuss them. In Sec. \ref{sec:SumCon}, we present the conclusion.

	\section{\label{sec:FBA}\boldmath The forward-backward asymmetry induced $CP$ asymmetry}

	\begin{figure}[H]
		\centering
		\begin{tikzpicture}[
			>={Stealth[length=3mm, width=2.5mm]}, 
			vector/.style={line width=1.2pt, ->}, 
			label/.style={font=\Large}            
			]
			
			\coordinate (O) at (0,0);
			
			\draw[vector] (-4,0) node[left, label] {$D^+$} -- (O);
			
			\draw[vector] (O) -- (4,0) node[right, label] {$K^+$};
			
			\draw[vector] (O) -- (45:4.2) node[above right=-2pt, label] {$\pi^+$};
			
			\draw[vector] (O) -- (225:4.2) node[left=2pt, label] {$K^-$};
			
			\draw[line width=1pt] (1.2,0) arc (0:45:1.2);
			\node[label] at (22.5:1.8) {$\theta$};
			
		\end{tikzpicture}
		\caption{The definition of $\theta$ in the ${D}^{+}\rightarrow K^{+}K^{-}\pi^{+}$ decay channel.}
		\label{FIG:com}
	\end{figure}
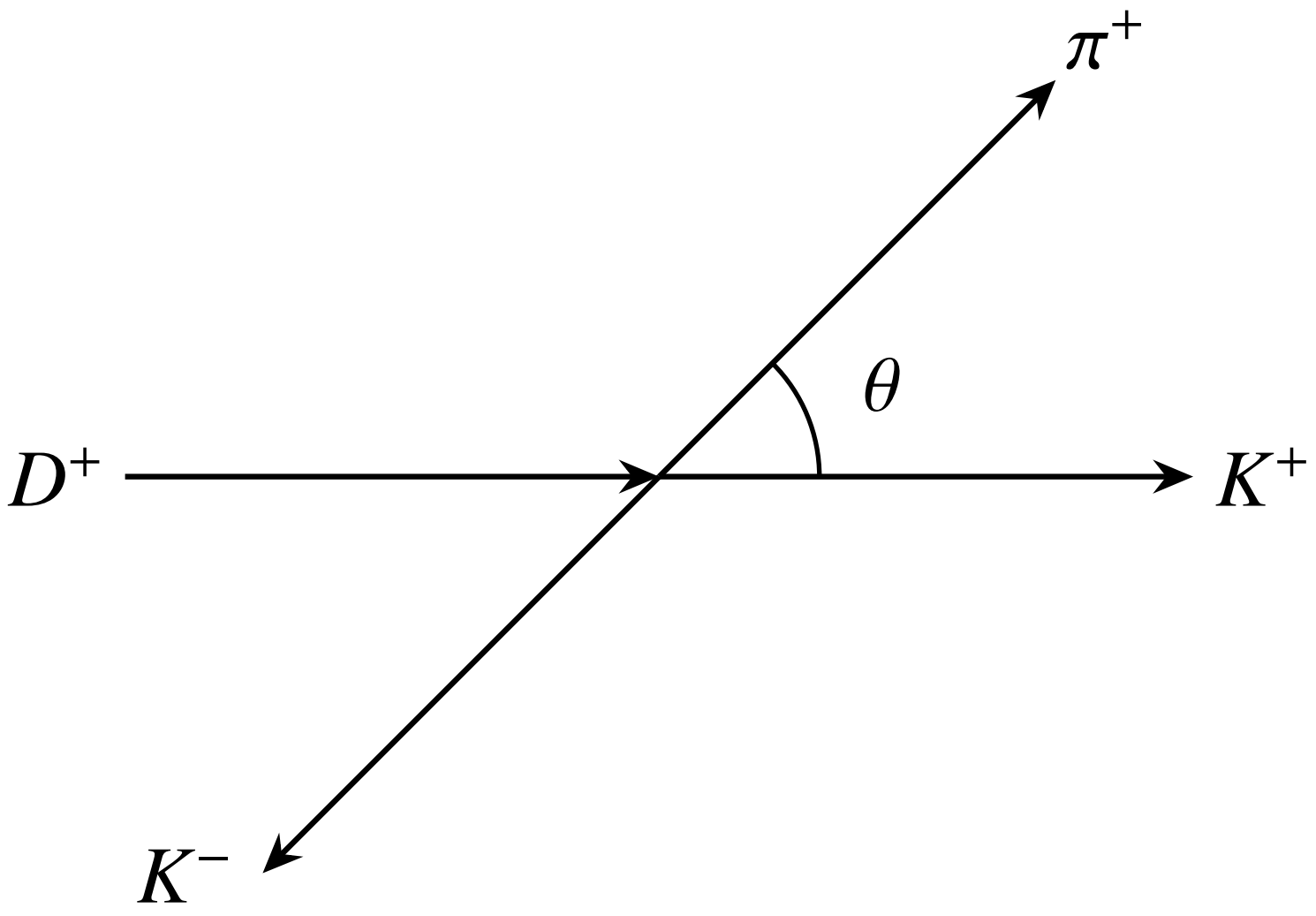	
	
	We consider the three-body decay $H\to M_1M_2M_3$, where $H$ is a heavy pseudoscalar meson and $M_i\,(i=1,2,3)$ are light pseudoscalar mesons. In the center-of-mass (C.O.M.) frame of the $M_1M_2$ system, we define the helicity angle $\theta$ as the angle between the momentum of $M_1$ and that of the initial meson $H$ (or $M_3$), as illustrated in Fig.~\ref{FIG:com}.
	
	For $D^+\to K^+K^-\pi^+$, we take $M_1=\pi^+$, $M_2=K^-$ and $M_3=K^+$. For the CP-conjugate decay $D^-\to K^-K^+\pi^-$, the corresponding helicity angle $\bar{\theta}$ is defined as the angle between the momenta of $\pi^-$ and $D^-$ in the $K^+\pi^-$ rest frame.
	
	The decay amplitude can be  parameterized as
	\begin{equation}
		\mathcal{M}=\sum_l \mathcal{A}_lP_l(\cos\theta),
		\label{eq:FBA_partial_wave}
	\end{equation}
	where $P_l (\cos\theta)$ is the Legendre polynomial and $l$ denotes the quantum number of the angular momentum between $M_3$ and the $M_1M_2$ system. Since the mother particle and all final-state particles in this decay are pseudoscalar particles, $l$ is also the spin quantum number of the intermediate $M_1M_2$ resonance.
	
	The forward-backward asymmetry (FBA) is defined by isolating the phase space into the two regions $\cos\theta>0$ and $\cos\theta<0$ \cite{Zhang:2021zhr}:
	\begin{equation}
		A^{FB}
		=
		\frac{
			\displaystyle
			\int_0^1
			\left\langle |\mathcal{M}|^2 \right\rangle d\cos\theta
			-
			\int_{-1}^{0}
			\left\langle |\mathcal{M}|^2 \right\rangle d\cos\theta
		}{
			\displaystyle
			\int_{-1}^{1}
			\left\langle |\mathcal{M}|^2 \right\rangle d\cos\theta
		},
		\label{eq:FBA_def}
	\end{equation}
	where $\langle\cdots\rangle$ denotes the integration over phase space other than $\cos\theta$, or equivalently over the chosen invariant mass interval of the two-body subsystem, with $\cos\theta$ kept fixed. It is straightforward to prove that \cite{Hu:2022eql}
	\begin{equation}
		A^{FB}
		=
		\frac{
			2
		}{
			\displaystyle
			\sum_j
			\frac{\left\langle |\mathcal{A}_j|^2\right\rangle}{2j+1}
		}
		\sum_{\substack{even\,l\\ odd\,k}}
		f_{lk}\,
		{\Re}
		\left(
		\left\langle
		\mathcal{A}_l\mathcal{A}_k^{*}
		\right\rangle
		\right),
		\label{eq:FBA_even_odd}
	\end{equation}
	where $f_{lk}=\int_0^1P_l(\cos\theta)P_k(\cos\theta)d\cos\theta=\frac{(-1)^{(l+k+1)/2}l!k!}{2^{l+k-1}(l-k)(l+k+1)\left[(l/2)!\right]^2\left\{[(k-1)/2]!\right\}^2}$.
	Eq.~\eqref{eq:FBA_even_odd} shows that FBA is generated only by the interference terms between even and odd partial waves. In the resonance region under study, the relevant interference is mainly between the scalar and vector contributions, corresponding to the $S$-wave and $P$-wave amplitudes, respectively. Therefore, keeping only the $l=0$ and $l=1$ terms in Eq.~\eqref{eq:FBA_even_odd}, the FBA can be expressed as
	\begin{equation}
		A^{FB}
		=
		\frac{
			{\Re}
			\left(
			\left\langle
			\mathcal{A}_P\mathcal{A}_S^{*}
			\right\rangle
			\right)
		}{
			\displaystyle
			\frac{\left\langle |\mathcal{A}_P|^2\right\rangle}{3}
			+
			\left\langle |\mathcal{A}_S|^2\right\rangle
		},
		\label{eq:FBA_SP}
	\end{equation}
	so in an overlapping region of scalar and vector resonances, the FBA is proportional to the real part of the $S$-$P$ interference.
	
	The FBA induced CP asymmetry (FB-CPA) is  defined as
	\begin{equation}
		A_{CP}^{FB}
		=
		\frac{1}{2}
		\left(
		A^{FB}
		-
		\overline{A^{FB}}
		\right),
		\label{eq:AFBCP_def}
	\end{equation}
	where the factor $1/2$ ensures the normalization of this observable. The FBA arises from the interference between even and odd waves. The FB-CPA measures the difference between the normalized interference contributions in the decay and its CP-conjugate process.

	\section{\label{sec:DecayAmp} The decay amplitude of ${D}^{+}\rightarrow K^{+}K^{-}\pi^{+}$ in the $\overline K_0^*(700)$--$\overline K^*(892)^0$ interference region}
	
	In the region of the $K^- \pi^+$ system near the resonance states $\overline{K}_0^*(700)$ and $\overline{K}^*(892)^0$, we retain the contributions from two cascading processes: $D^+\to\overline{K}_0^*(700)(\to K^{-}\pi^{+})K^{+}$ and $D^+\to\overline{K}^*(892)^0(\to K^- \pi^+)K^{+}$. For brevity, we denote the scalar resonance $\overline{K}_0^*(700)$ by $S$ and the vector resonance $\overline{K}^*(892)^0$ by $P$.
	
	The scalar part is written in terms of
	\begin{equation}
		\begin{aligned}
			\mathcal W_S=\frac{G_F}{\sqrt{2}}\Bigg\{-V_{us}V_{cs}^{*}a_2f_K\left(m_{D}^{2}-m_{K_{0}^{*}}^{2}\right)F_{0}^{D\rightarrow {K}_{0}^{*}}  +V_{ud}V_{cd}^{*}\,\rho e^{i\varphi}\Bigg\},
			\label{eq:WS_def}
		\end{aligned}
	\end{equation}
	where $F_{0}^{D\to K^{\ast}_0}$ is the form factor for the corresponding transition $D^+\to \overline{K}^\ast_0(700)$, and $f_{K}$ is the decay constant.
	
	Within the present framework, the quantitative treatment of weak annihilation contributions remains theoretically uncertain. In contrast to $B$ meson decays, where factorization can be justified in the heavy quark limit \cite{Beneke:2000ry}, long-distance final-state interactions are expected to be important in charm decays and may give rise to considerable weak annihilation effects \cite{Cheng:2012wr}. Such nonperturbative effects may therefore be important, especially in channels involving the broad scalar resonance $K_0^*(700)$.
	
	We describe the weak annihilation amplitude phenomenologically in terms of two parameters, $\rho$ and $\varphi$, the magnitude and the strong phase. The magnitude $\rho$ has units of $\mathrm{GeV}^3$. These parameters cannot be calculated reliably from first principles at present, and we therefore constrain them using the two-body branching ratio inferred from the $D^+\to \overline{K}_0^*(700)(\to K^-\pi^+)K^+$ cascade.
	
	For the resonant part of the three-body decay amplitude, we describe the intermediate resonance states by the Breit-Wigner factor. The scalar amplitude associated with the resonance $K_0^*(700)$ is written as
	\begin{equation}
		\mathcal M_S=\frac{g_{K_0^*K\pi}\,\mathcal W_S}{s-m_{K_0^*}^2+i m_{K_0^*}\Gamma_{K_0^*}} .
		\label{eq:MS_def}
	\end{equation}
	
	The vector part is written in terms of
	\begin{equation}
		\begin{aligned}
			\mathcal W_P=
			&\frac{G_F}{\sqrt{2}}\left( \frac{s_{K^+\pi^+,\max}-s_{K^+\pi^+,\min}}{2} \right) \\
			&\times \Bigg\{ V_{us}V_{cs}^{*}\,2a_2f_Km_{K^{*0}}A_{0}^{D\rightarrow K^{*0}} +V_{ud}V_{cd}^{*}c_1\chi_{s}^{A}e^{i\phi_{s}^{A}}f_Dm_D\frac{f_K}{f_{\pi}}\frac{f_{K^{*0}}}{f_{\rho}} \\
			&-V_{ub}V_{cb}^{*}\Bigg[ 2\left( a_4-r_{X}a_6 \right) f_Km_{K^{*0}}A_{0}^{D\rightarrow K^{*0}} +4a_6g_S\frac{1}{m_{D}^{2}-m_{\pi}^{2}}\left( f_{\pi}m^0_{\pi} \right) \left( f_D\frac{m_{D}^{2}}{m_c} \right) \\
			&+c_3\chi_{s}^{A}e^{i\phi_{s}^{A}}f_Dm_D\frac{f_K}{f_{\pi}}\frac{f_{K^{*0}}}{f_{\rho}} \Bigg] \Bigg\},
			\label{eq:WP_def}
		\end{aligned}
	\end{equation}
	with the chiral factor $r_{X}=2m^{K}_0/m_c$ and the strong coupling constant $g_S=4.6$ \cite{Qin:2013tje}, where $A_{0}^{D\to K^{\ast 0}}$ is the form factor for the corresponding transition $D^+\to \overline{K}^\ast(892)^0$, $f_{K^{\ast 0}}$, $f_{K}$, $f_{\pi}$, $f_{D}$, $f_{\rho}$ are the decay constants, $s_{K^{+}\pi^{+},\text{max}}$ and $s_{K^{+}\pi^{+},\text{min}}$ are the maximum and minimum values of $s_{K^{+}\pi^{+}}$, $\chi_{s}^{A}$, $\phi_{s}^{A}$ are the nonperturbative parameters obtained from the global fit. 
	
	All the $a_{i}$'s are built up from the Wilson coefficients $c_{i}$'s, and take the form $a_{i}=c_{i}+c_{i+1}/N_{c}^{\text{eff}}$ for odd $i$ and $a_{i}=c_{i}+c_{i-1}/N_{c}^{\text{eff}}$ for even $i$, where $N_{c}^{\text{eff}}$ is the effective color number.
	
	Similarly, the vector contribution associated with the resonance $\overline{K}^*(892)^0$ is given by
	\begin{equation}
		\mathcal M_P
		=\frac{g_{K^{*0}K\pi}\,\mathcal W_P}{s-m_{K^{*0}}^2+i m_{K^{*0}}\Gamma_{K^{*0}}}\cos\theta .
		\label{eq:MP_def}
	\end{equation}
	
	The total amplitude in the interference region is taken as
	\begin{equation}
		\mathcal M=\mathcal M_S+e^{i\delta}\mathcal M_P,
		\label{eq:total_amp_def}
	\end{equation}
	here $\delta$ represents the relative phase between the two cascade decay amplitudes mentioned above.

	The values of the strong coupling constants $g_{K^{*}_{0} K\pi}$ and $g_{K^{\ast 0} K\pi}$ are determined by the partial decay widths:
	\begin{equation}
		\begin{aligned}
			\Gamma_{K^{*}_{0} K\pi}=\frac{p_c}{8\pi m_{K^*_0}^2}g_{K^{*}_{0} K\pi}^2,\qquad
			\Gamma_{K^{* 0} K\pi}=\frac{2}{3}\,\frac{p_c^3}{4\pi m_{K^{*0}}^2}g_{K^{*0} K\pi}^2,
			\label{eq:strong_couplings}
		\end{aligned}
	\end{equation}
	where $\Gamma_{K^{*}_{0} K\pi}$ and $\Gamma_{K^{*0} K\pi}$ are the decay widths for $K^{*}_{0}(700)\to K\pi$ and ${K^{*}(892)^{0}\to K\pi}$, respectively, and $p_c$ is the momentum of $K$ or $\pi$ in the rest frame of $K^{*}_{0}(700)$ or $K^{*}(892)^{0}$.
	
	\clearpage

	\section{\label{sec:ResDis} Results and Discussion}
	
	\begin{table}[H]
		\centering
		\begin{threeparttable}
		\caption{\label{InputParameters} Summary of input parameters.}
		\renewcommand{\arraystretch}{1.4} 
		\begin{tabular}{@{} l l c @{}}
			\toprule
			\textbf{Parameters} & \textbf{Input data} & \textbf{References} \\
			\midrule
			
			\multirow{2}{*}{Wilson coefficients} 
			& $c_1=-0.51, \quad c_2=1.27, \quad c_3=0.028$ & \multirow{2}{*}{\cite{Li:2012cfa}} \\
			& $c_4=-0.065, \quad c_5=0.021, \quad c_6=-0.058$ & \\ 
			\midrule
			
			\multirow{1}{*}{Form factors} & $A_{0}^{D\rightarrow K^{*0}}=0.73$, \quad $F_{0}^{D\rightarrow {K}_{0}^{*}}=0.39$\tnote{a} & \cite{Qin:2013tje,Wang:2025nze}\\ 
			\midrule
			
			\multirow{3}{*}{Decay constants} 
			& $f_D = 213\,\text{MeV}, \quad f_K = 156\,\text{MeV}$ & \multirow{3}{*}{\cite{ParticleDataGroup:2026mpi,Sun:2015enu,Ball:2004rg}} \\
			& $f_{\rho}=221\,\text{MeV}, \quad f_{\pi}=130\,\text{MeV}$ & \\
			& $f_{K^{*}(892)^{0}} = 217\,\text{MeV}$ & \\
			\midrule
			
			\multirow{3}{*}{\shortstack[l]{Masses, decay widths,\\ and branching ratio}} 
			& $m_{K^\ast_0(700)}=838\,\text{MeV}, \quad \Gamma_{K^\ast_0(700)}=463\,\text{MeV}$ & \multirow{3}{*}{\cite{ParticleDataGroup:2026mpi}} \\
			& $m_{K^\ast(892)^0}=896\,\text{MeV}, \quad \Gamma_{K^\ast(892)^0}=47\,\text{MeV}$ & \\
			& $BR_{K^\ast_0(700) K\pi}=100\%, \quad BR_{K^\ast(892)^0 K\pi}=100\%$ & \\
			\midrule
			
			\multirow{1}{*}{Nonperturbative parameters} & $\chi_s^A=0.1$, \quad $\phi_s^A=1.6$ & \cite{Qin:2013tje} \\ 
			\bottomrule
			\end{tabular}
			
			\begin{tablenotes}[flushleft]
			\linespread{1.1}\footnotesize
			\item[a] Wang et al.~\cite{Wang:2025nze} report $f^+(0)=0.39\pm0.08$. With the kinematic relation \mbox{$f^0(0)=f^+(0)$}, we approximate $F_0(m_K^2)$ by the central value of $f^0(0)$. At a fixed branching ratio, varying $F_0$ within its uncertainty changes which combinations of $\rho$ and $\varphi$ are allowed, but both FB-CPAs can still reach $\mathcal{O}(10^{-4})$.
			\end{tablenotes}			
		\end{threeparttable}
	\end{table}
	
	\clearpage
	
	For the weak transition $D^+\to \overline{K}_0^*(700)K^+$, this weak decay amplitude is written in Eq.~\eqref{eq:WS_def}. It consists of a factorizable term and an annihilation term. The latter is not reliably determined within factorization, therefore we denote an effective parameter by $z= \rho e^{i\varphi}$. In this convention, $z$ has the same dimension as the factorizable term inside Eq.~\eqref{eq:WS_def}.
	
	The branching ratio is related to the amplitude for the weak transition $D^+\to \overline{K}_0^*(700)K^+$ by
	\begin{equation}
		\mathcal B
		=
		\frac{\tau_D}{\hbar}
		\frac{|\vec p\,|}{8\pi m_D^2}
		\left|\mathcal W_S\right|^2 ,
		\label{eq:Br_WS}
	\end{equation}
	where
	\begin{equation}
		|\vec p\,|
		=
		\frac{
			\sqrt{
				\left[m_D^2-(m_K+m_{K_0^*})^2\right]
				\left[m_D^2-(m_K-m_{K_0^*})^2\right]}
		}{2m_D},
	\end{equation}
	substituting Eq.~\eqref{eq:WS_def} into Eq.~\eqref{eq:Br_WS}, one obtains
	\begin{equation}
		\mathcal B
		=
		\left(\frac{G_F}{\sqrt{2}}\right)^2
		\frac{\tau_D}{\hbar}
		\frac{|\vec p\,|}{8\pi m_D^2}
		\left|
		- V_{us}V_{cs}^{*}\,
		a_2 f_K
		\left(m_D^2-m_{K_0^*}^2\right)
		F_0^{D\to K_0^*}
		+
		V_{ud}V_{cd}^{*}z
		\right|^2.
		\label{eq:Br_z}
	\end{equation}
	
	The experimental branching ratio of the cascade decay $D^+\to \overline{K}_0^*(700)(\to K^-\pi^+)K^+$ is $\mathcal B_{\mathrm{exp}}=(6.7^{+3.5}_{-2.1})\times 10^{-4}$ \cite{ParticleDataGroup:2026mpi}. Using isospin symmetry and taking $\mathcal B(\overline{K}_0^*(700)\to K\pi)=1$, we obtain $\mathcal B(\overline{K}_0^*(700)\to K^-\pi^+)=2/3$. We therefore estimate the two-body branching ratio as $\mathcal B(D^+\to \overline{K}_0^*(700)K^+)= \frac{3}{2}\mathcal B_{\mathrm{exp}}=(1.005^{+0.525}_{-0.315})\times 10^{-3}$, which we use in our analysis.
	For a fixed value of the branching ratio, Eq.~\eqref{eq:Br_z} gives
	\begin{equation}
		\left|
		z
		-
		\frac{
			V_{us}V_{cs}^{*}\,
			a_2 f_K
			\left(m_D^2-m_{K_0^*}^2\right)
			F_0^{D\to K_0^*}
		}{
			V_{ud}V_{cd}^{*}
		}
		\right|
		=
		\sqrt{
			\frac{
				\mathcal B
			}{
				\left(\dfrac{G_F}{\sqrt{2}}\right)^2
				\dfrac{\tau_D}{\hbar}
				\dfrac{|\vec p\,|}{8\pi m_D^2}
				\left|V_{ud}V_{cd}^{*}\right|^2
			}
		}.
		\label{eq:z_circle}
	\end{equation}
	
\begin{figure}[H]
		\centering
		\includegraphics[width=0.8\linewidth]{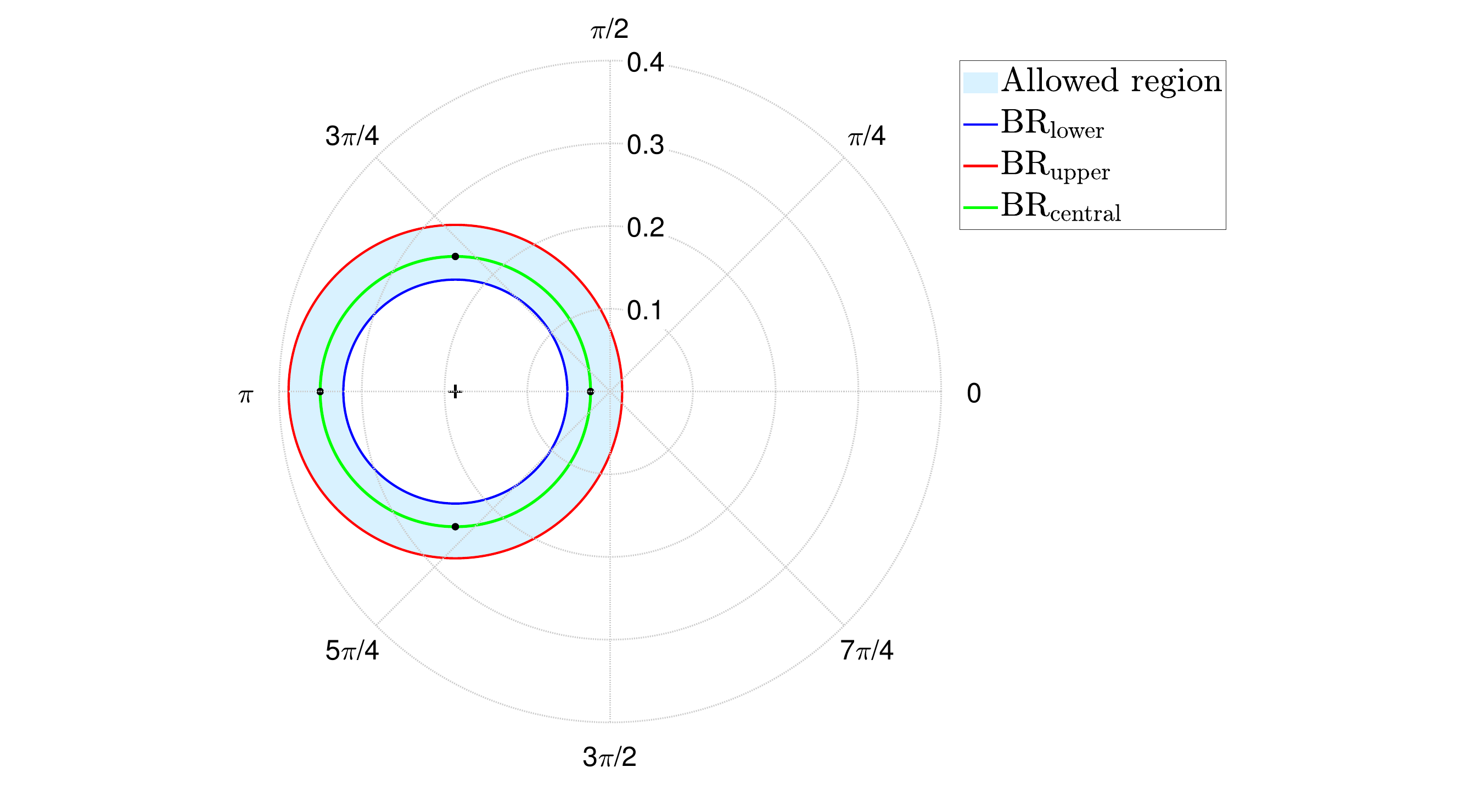}
		\caption{The allowed region for the complex parameter $z= \rho e^{i\varphi}$ is shown in polar coordinates with radial coordinate $\rho$ and angular coordinate $\varphi$. The blue, red, and green circles represent the lower bound, upper bound, and central value of the two-body branching ratio $\mathcal B(D^+\to \overline{K}_0^*(700)K^+)$, respectively. The shaded region between the blue and red circles represents the parameter space allowed by the range of the two-body branching ratio. The cross mark indicates the common center of the three circles, while the black dots represent four typical points corresponding to the central value.}
		\label{fig:fit_result}
	\end{figure}

	Thus, a fixed branching ratio defines a circle in the complex $z$ plane. The annular region shown in Fig.~\ref{fig:fit_result} results from varying the two-body branching ratio $\mathcal B(D^+\to \overline{K}_0^*(700)K^+)$ within its uncertainty.
	
	In the following analysis, we choose four typical points on the circle obtained from the central value of the branching ratio:
	\begin{table}[H]
		\centering
		\caption{Typical points for the effective annihilation parameter.}
		\begin{tabular}{c@{\quad}c@{\quad}c}
			\toprule
			Point & $\rho\,(\mathrm{GeV}^3)$ & $\varphi$ \\
			\midrule
			Left   & 0.35 & $\pi$ \\
			Right  & 0.024 & $\pi$ \\
			Top    & 0.248 & $0.77\pi$ \\
			Bottom & 0.248 & $1.23\pi$ \\
			\bottomrule
		\end{tabular}
		\label{tab:fit_points}
	\end{table}
	The four points listed in Table~\ref{tab:fit_points} reproduce the same branching ratio but correspond to different magnitudes and strong phases of the annihilation amplitude. We use them to examine the sensitivity of the predicted CP asymmetries to the unknown annihilation contribution. In our numerical analysis, $N_c^{\mathrm{eff}}=3$ is taken as the reference choice for the factorizable amplitudes, with the remaining annihilation terms described by the phenomenological parameters introduced above.
	
	\begin{figure}[H]
		\centering
		\subfloat[$\rho=0.35$ and $\varphi=\pi$]{
			\includegraphics[width=0.48\linewidth]{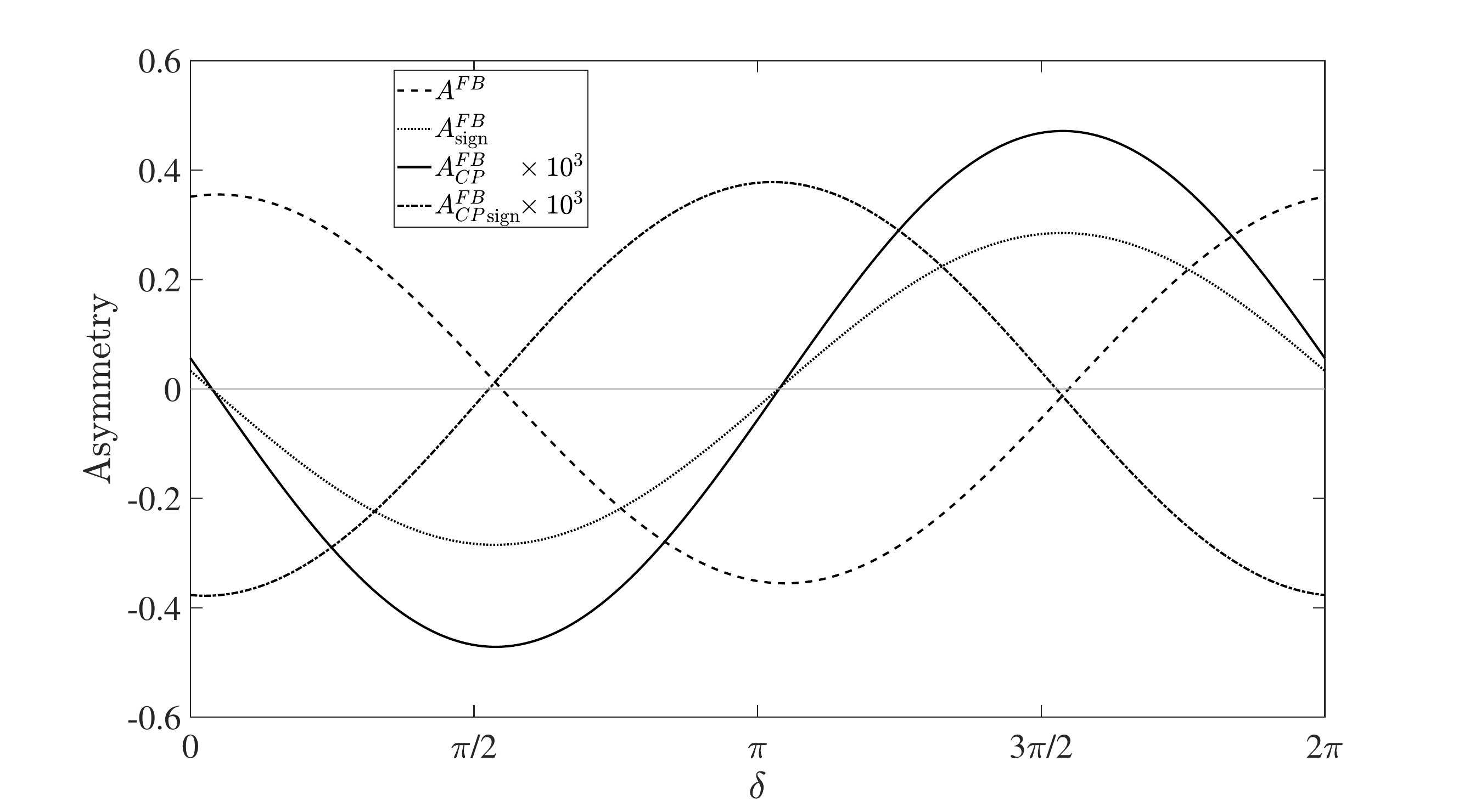}
		}\hfill
		\subfloat[$\rho=0.024$ and $\varphi=\pi$]{
			\includegraphics[width=0.48\linewidth]{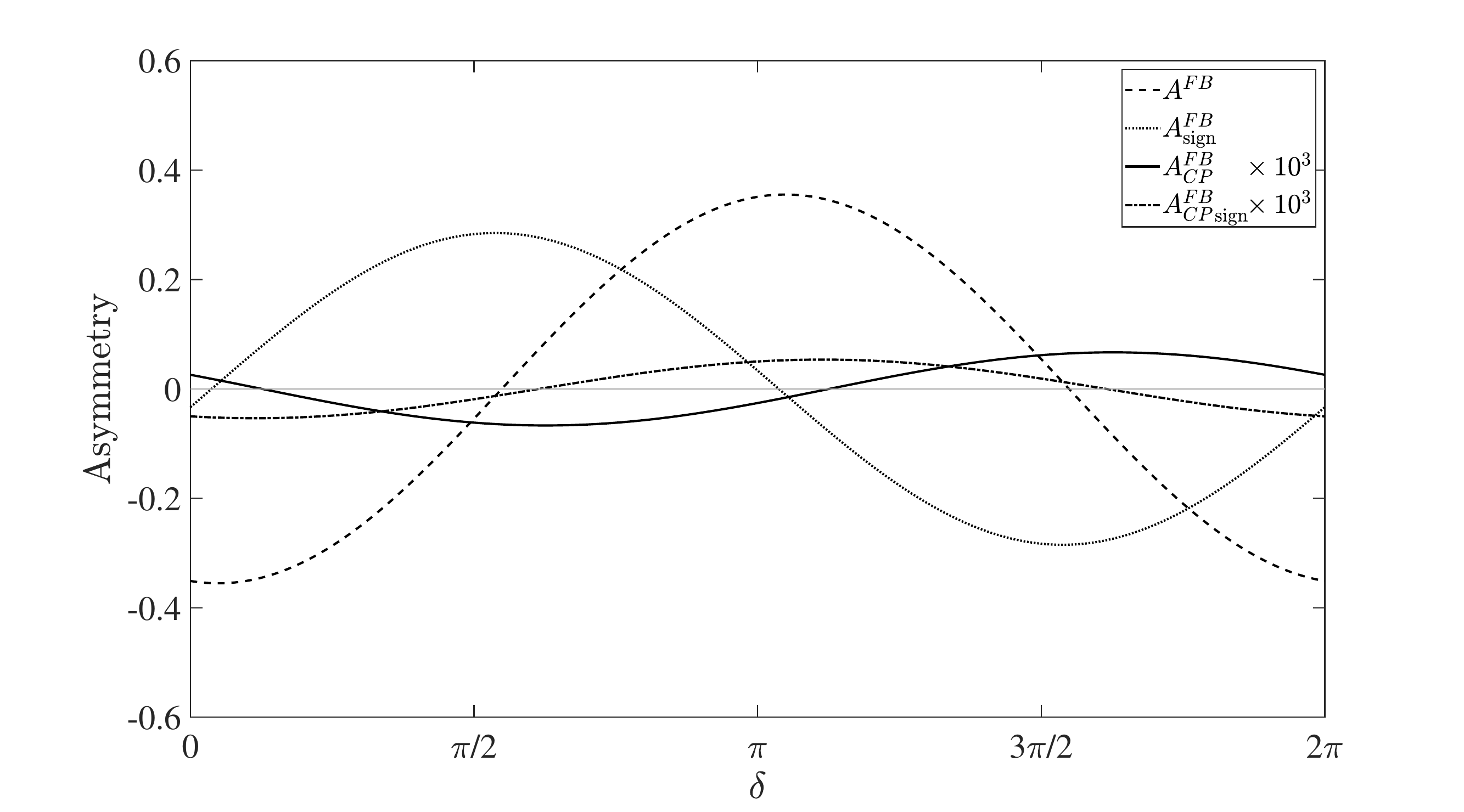}
		}\\
		\subfloat[$\rho=0.248$ and $\varphi=0.77\pi$]{
			\includegraphics[width=0.48\linewidth]{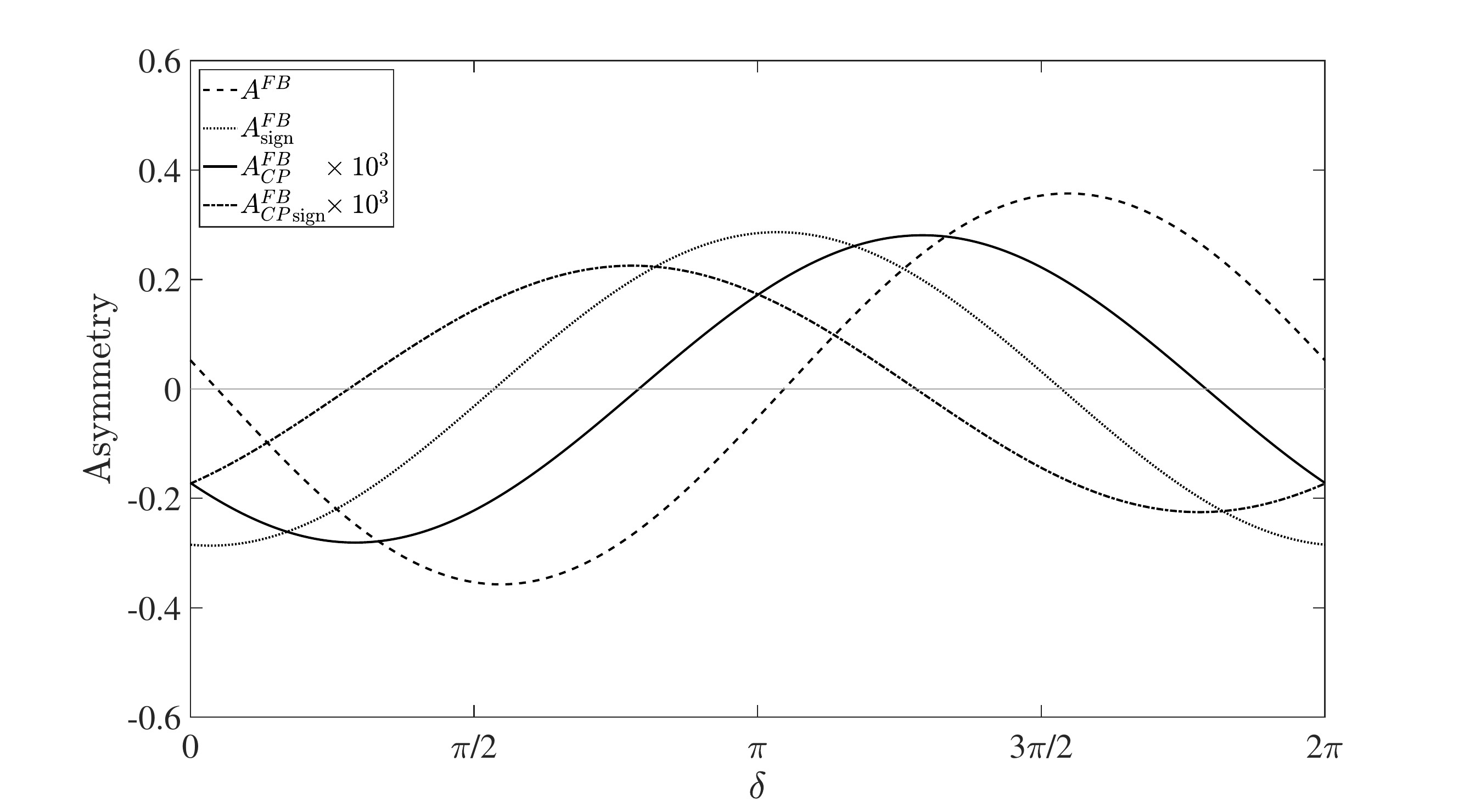}
		}\hfill
		\subfloat[$\rho=0.248$ and $\varphi=1.23\pi$]{
			\includegraphics[width=0.48\linewidth]{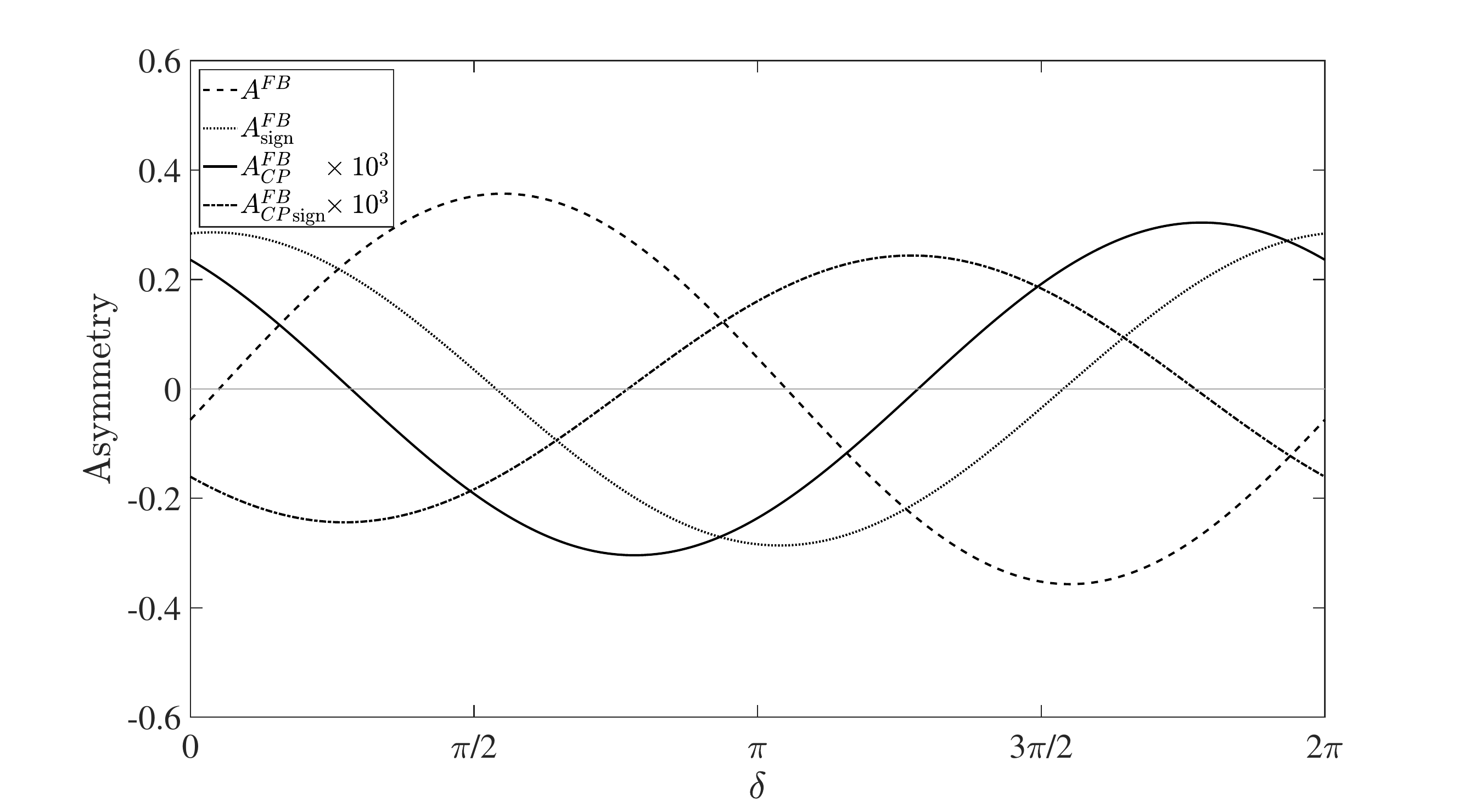}
		}\\
		\caption{The $\delta$-dependence of $A^{FB}$, $A_{\mathrm{sign}}^{FB}$, $A_{CP}^{FB}$ and  $A_{CP\,\mathrm{sign}}^{FB}$ of the decay channel ${D}^{+}\rightarrow K^{+}K^{-}\pi^{+}$ for  $N_{c}^{\text{eff}}=3$. The dashed, dotted, solid and dash-dotted lines represent $A^{FB}$, $A_{\mathrm{sign}}^{FB}$, $A_{CP}^{FB}$ and  $A_{CP\,\mathrm{sign}}^{FB}$, respectively. The integration range is $0.6\,\mathrm{GeV}^2<s<1.0\,\mathrm{GeV}^2$. For display, $A_{CP}^{FB}$ and $A_{CP\,\mathrm{sign}}^{FB}$ are multiplied by $10^3$. $A^{FB}$ and $\overline{A^{FB}}$, as well as $A_{\mathrm{sign}}^{FB}$ and $\overline{A_{\mathrm{sign}}^{FB}}$, are almost indistinguishable at the present scale; only one line from each pair is shown.}
		\label{FIG:CP}
	\end{figure}
	
    In Figs.~\ref{FIG:CP}(a) and \ref{FIG:CP}(b), $A^{FB}$ changes sign near $\delta=\pi/2$ and $3\pi/2$, while $A_{CP}^{FB}$ does not. Near $\delta=0$ and $\pi$, $A^{FB}$ does not change sign, while $A_{CP}^{FB}$ does. In Figs.~\ref{FIG:CP}(c) and \ref{FIG:CP}(d), $A^{FB}$ changes sign near $\delta=0$ and $\pi$, but not near $\delta=\pi/2$ and $3\pi/2$. $A_{CP}^{FB}$ changes sign near $\delta=0.8\pi$ and $1.8\pi$ in Fig.~\ref{FIG:CP}(c), and near $\delta=\pi/4$ and $5\pi/4$ in Fig.~\ref{FIG:CP}(d). Comparing Figs.~\ref{FIG:CP}(a) and~\ref{FIG:CP}(b) with Figs.~\ref{FIG:CP}(c) and~\ref{FIG:CP}(d) shows that the corresponding zeros of $A^{FB}$ and $A_{CP}^{FB}$ shift in opposite directions. Eq.~\eqref{eq:WS_def} can be written as
		$$\mathcal W_S=\frac{G_F}{\sqrt{2}}V_{ud}V_{cd}^{*}(z-z_c), \qquad z_c=\frac{V_{us}V_{cs}^{*}}{V_{ud}V_{cd}^{*}}\, a_2 f_K(m_D^2-m_{K_0^*}^2)F_0^{D\to K_0^*},$$
	where $z_c$ is the center of the circle in Eq.~\eqref{eq:z_circle}. The displacements $z-z_c$ in Figs.~\ref{FIG:CP}(a) and~\ref{FIG:CP}(b) are nearly parallel to the real axis, and those in Figs.~\ref{FIG:CP}(c) and~\ref{FIG:CP}(d) to the imaginary axis. With the vector amplitude fixed, this accounts for the shift of about $\pi/2$ in the zeros of $A^{FB}$. 
	
	Under CP conjugation, the weak phases change sign while the strong phases remain unchanged. This can slightly shift the FBA lines of $D^+$ and $D^-$ relative to each other. Consequently, when $A^{FB}$ vanishes, $\overline{A^{FB}}$ may remain nonzero, so that the zero positions of $A^{FB}$ and $A_{CP}^{FB}$ can differ, as shown in Fig.~\ref{FIG:CP}.
	
	For cascade decays dominated by two resonant contributions, the FBA arises from the interference between different partial waves. When the $S$-wave and $P$-wave interference is dominant, $A^{FB}$ is mainly governed by the real part of the interference term, proportional to ${\Re}\left(\left\langle\mathcal{A}_P\mathcal{A}_S^{*}\right\rangle\right)$ \cite{Yang:2024gen}. The $s$-dependent interference contribution may change sign across the resonance region, so that part of it can be canceled after integration over a local region \cite{Qi:2024zau}. Following Ref.~\cite{Qi:2024zau}, we introduce the sign factor $\mathrm{sgn}(s-m_P^2)$ in the definition of the observables. The corresponding FBA and its induced CP asymmetry are denoted by $A_{\mathrm{sign}}^{FB}$ and $A_{CP\,\mathrm{sign}}^{FB}$, respectively, with the sign factor defined as
	
	\begin{equation}
		\mathrm{sgn} (x)=\left\{
		\begin{array}{cc}
			+1,(x>0) \\
			-1,(x<0) \\
		\end{array}
		\right.,
	\end{equation}
	and the sign factor is chosen to be $\mathrm{sgn}(s-m_P^2)$, where $s$ is the squared invariant mass of the $K^-\pi^+$ pair ($K^+\pi^-$ for $D^-$), and $m_P$ is the mass of the $P$-wave resonance. So the FBA with the sign factor ($A_{\mathrm{sign}}^{FB}$) is defined as
	\begin{equation}
		A_{\mathrm{sign}}^{FB}
		=
		\frac{
			\displaystyle
			\int_0^1
			\left\langle
			|\mathcal{M}|^2 \mathrm{sgn}(s-m_P^2)
			\right\rangle d\cos\theta
			-
			\int_{-1}^{0}
			\left\langle
			|\mathcal{M}|^2 \mathrm{sgn}(s-m_P^2)
			\right\rangle d\cos\theta
		}{
			\displaystyle
			\int_{-1}^{1}
			\left\langle |\mathcal{M}|^2 \right\rangle d\cos\theta
		}.
	\end{equation}
	
	We then define the FBA induced CP asymmetry with the sign factor ($A_{CP\,\mathrm{sign}}^{FB}$) as
	\begin{equation}
		A_{CP\,\mathrm{sign}}^{FB}
		=
		\frac{1}{2}
		\left(
		A_{\mathrm{sign}}^{FB}
		-
		\overline{A_{\mathrm{sign}}^{FB}}
		\right).
		\label{eq:AFBCP_sign_def}
	\end{equation}
	
	LHCb measured $A_{CP|S}$ in the $\bar K^{*0}K^+$ region by combining the asymmetries in four quadrants with alternating signs~\cite{LHCb:2024rkp}. This observable is sensitive to a local CP asymmetry that changes sign between adjacent quadrants. The factor $\mathrm{sgn}(s-m_P^2)$ in $A_{CP\,\mathrm{sign}}^{FB}$ gives the contributions from $s<m_P^2$ and $s>m_P^2$ opposite signs.
	
	In Figs.~\ref{FIG:CP}(a) and \ref{FIG:CP}(b), $A_{\mathrm{sign}}^{FB}$ changes sign near $\delta=0$ and $\pi$, and $A_{CP\,\mathrm{sign}}^{FB}$ near $\delta=\pi/2$ and $3\pi/2$. In Figs.~\ref{FIG:CP}(c) and \ref{FIG:CP}(d), $A_{\mathrm{sign}}^{FB}$ changes sign near $\delta=\pi/2$ and $3\pi/2$. $A_{CP\,\mathrm{sign}}^{FB}$ crosses zero near $\delta=\pi/3$ and $4\pi/3$ in Fig.~\ref{FIG:CP}(c), and near $\delta=3\pi/4$ and $7\pi/4$ in Fig.~\ref{FIG:CP}(d). The factor $\mathrm{sgn}(s-m_P^2)$ reverses the sign of the $s<m_P^2$ contribution to the interference integral. In Fig.~\ref{FIG:CP}, the zeros of $A_{\mathrm{sign}}^{FB}$ are shifted by about $\pi/2$ in $\delta$ relative to those of $A^{FB}$, and likewise for $A_{CP\,\mathrm{sign}}^{FB}$ relative to $A_{CP}^{FB}$. Both $A_{CP}^{FB}$ and $A_{CP\,\mathrm{sign}}^{FB}$ can reach magnitudes of order $10^{-4}$.
	
	Fig.~\ref{FIG:CP} also shows that $A_{CP}^{FB}$ and $A_{CP\,\mathrm{sign}}^{FB}$ do not necessarily vanish simultaneously at the same strong phase values. In particular, $A_{CP\,\mathrm{sign}}^{FB}$ may remain nonzero when $A_{CP}^{FB}$ is zero. A zero value of $A_{CP}^{FB}$ therefore does not indicate CP conservation by itself. It only shows that the difference between the forward-backward asymmetries of the two CP-conjugate decays vanishes for the specific strong phase. A nonzero $A_{CP\,\mathrm{sign}}^{FB}$ indicates CP violation in the same phase space region.
	
	The effect of the sign factor can be understood by splitting the contributions on both sides of $s=m_P^2$. In the selected region $0.6\,\mathrm{GeV}^2<s<1.0\,\mathrm{GeV}^2$, let $N_-$ and $N_+$ denote the differences in forward and backward decay rates obtained by integrating over $s<m_P^2$ and $s>m_P^2$, respectively. Writing $D$ for the decay rate integrated over the full interval, we have
	\begin{equation}
		A^{FB} = \frac{N_+ + N_-}{D},  
	\end{equation}
	\begin{equation}
	    A_{\mathrm{sign}}^{FB} = \frac{N_+ - N_-}{D}.
	\end{equation}
	Because the sign factor appears only in the numerator, $A^{FB}$ and $A_{\mathrm{sign}}^{FB}$ share the same denominator $D$.
	For CP-conjugate decay processes, the corresponding quantities are denoted as $\bar{N}_\pm$ and $\bar{D}$. We define:
	\begin{equation}
		C_{\pm} = \frac{1}{2} \left( \frac{N_{\pm}}{D} - \frac{\bar{N}_{\pm}}{\bar{D}} \right),
	\end{equation}
	where $C_-$ and $C_+$ are the  respective contributions from the regions $s<m_P^2$ and $s>m_P^2$ to the FB-CPA.
	
	Based on the definitions in Eqs.~\eqref{eq:AFBCP_def} and~\eqref{eq:AFBCP_sign_def}, we obtain
	\begin{equation}
		A_{CP}^{FB} = \frac{1}{2} (A^{FB} - \overline{A^{FB}}) = C_+ + C_-,
	\end{equation}
	\begin{equation}
		A_{CP\,\mathrm{sign}}^{FB} = \frac{1}{2} (A_{\mathrm{sign}}^{FB} - \overline{{A}_{\mathrm{sign}}^{FB}}) = C_+ - C_-,
	\end{equation}
	and hence
	\begin{equation}
		(A_{CP}^{FB})^2 - (A_{CP\,\mathrm{sign}}^{FB})^2 = 4C_+C_-.
		\label{eq:Cpm_identity}
	\end{equation}

    Thus, where $|A_{CP}^{FB}| > |A_{CP\,\mathrm{sign}}^{FB}|$, $C_+$ and $C_-$ have the same sign. For $A_{CP}^{FB}$, they enhance each other, whereas the sign factor introduces an offsetting effect. When the opposite inequality holds, the contributions from both sides have opposite signs and the sign factor leads them to enhance each other. For the four sets of parameters shown in Fig.~\ref{FIG:CP}, the maximum absolute value of $A_{CP\,\mathrm{sign}}^{FB}$ is less than the maximum absolute value of $A_{CP}^{FB}$ across the range of $\delta$. However, this does not mean the results at each $\delta$ are universally suppressed. For positions where the contributions from both sides cancel out in $A_{CP}^{FB}$, the absolute value of $A_{CP\,\mathrm{sign}}^{FB}$ may be larger.

	\section{\label{sec:SumCon} Summary and Conclusion}
	In this paper, we study the FBA and FB-CPA in $D^+\to K^+K^-\pi^+$. The analysis is carried out in the interference region between the scalar ${\overline{K}}^{*}_{0}(700)$ and the vector ${\overline{K}}^{*}(892)^{0}$. The annihilation contribution is treated phenomenologically, with its parameters constrained by the two-body branching ratio for $D^+\to\overline{K}_0^*(700)K^+$. We also consider the corresponding observables with the sign factor $\mathrm{sgn}(s-m_P^2)$. Compared with the conventional observables, observables with the sign factor show a different dependence on the strong phase and the sign-changing behavior. In our numerical analysis, the sign factor shifts the zero crossings of both the FBA and FB-CPA by about $\pi/2$. As Eq.~\eqref{eq:Cpm_identity} shows, the FB-CPA with the sign factor remains nonzero when the conventional FB-CPA vanishes through cancellation between the contributions from $s<m_P^2$ and $s>m_P^2$.
	
	In Fig.~\ref{FIG:CP}(a), $|A_{CP}^{FB}|$ and $|A_{CP\,\mathrm{sign}}^{FB}|$ peak at about $4.7\times10^{-4}$ and $3.8\times10^{-4}$, respectively. Both peak values are of the same order as the total uncertainty ($5.9\times10^{-4}$) in LHCb's measurement of $A_{CP|S}$ in the $\bar K^{*0}K^+$ region~\cite{LHCb:2024rkp}.
    Although their numerical size is small, the different behaviors of CPV reflect the structure of the ${\overline{K}}^{*}(892)^{0}$-${\overline{K}}^{*}_{0}(700)$ interference. Therefore these observables may be of use in future studies of resonance interference in charmed three-body decays.

	\clearpage
	\bibliography{yjy}
	
\end{document}